\documentclass{article}

\usepackage{PRIMEarxiv}

\usepackage[utf8]{inputenc} 
\usepackage[T1]{fontenc}    
\usepackage{hyperref}       
\usepackage{url}            
\usepackage{booktabs}       
\usepackage{amsfonts}       
\usepackage{nicefrac}       
\usepackage{microtype}      
\usepackage{lipsum}
\usepackage{fancyhdr}       
\usepackage{graphicx}       

\usepackage{adjustbox}
\usepackage{amsmath}
\usepackage{array}
\usepackage{booktabs}
\usepackage{longtable}
\usepackage{caption}
\usepackage{multirow}
\usepackage{multicol}
\usepackage{rotating}
\usepackage{tabularx}
\usepackage{url}
\usepackage[table,xcdraw]{xcolor}
\usepackage{hyperref} 
\usepackage{balance}

\title{
    UFOP-EEG: A two-session eight-channel dry-electrode EEG dataset for biometric and motor-task analysis
    \thanks{
        The authors would also like to thank the \textit{Fundacão de Amparo à Pesquisa do Estado de Minas Gerais} (FAPEMIG, grants APQ-01768-24), \textit{Coordenação de Aperfeiçoamento de Pessoal de Nível Superior} - Brazil (CAPES) - Finance Code 001, \textit{Conselho Nacional de Desenvolvimento Científico e Tecnológico} and Universidade Federal de Ouro Preto (PROPPI/UFOP) for supporting the development of this study.
    }
}

\author{
    Ederson N. F. G. Júnior$^1$, Guilherme A. L. Silva$^2$ and Pedro H. L. Silva$^3$\\
    $^1$Postgraduate Program in Computer Science, Federal University of Ouro Preto -- Ouro Preto, Brazil\\
    \texttt{ederson.junior@aluno.ufop.edu.br}\\
    $^2$Computing Department, Universidade Federal de São João del-Rei -- São João del-Rei, Brazil\\
    \texttt{guilherme.silva@ufsj.edu.br}\\
    $^3$ Computing Department, Federal University of Ouro Preto --
    Ouro Preto, Brazil\\
    \texttt{silvap@ufop.edu.br} \\
}

\begin{document}
\maketitle

\begin{abstract}
    The UFOP-EEG dataset contains raw, anonymized electroencephalography (EEG) recordings collected at the Federal University of Ouro Preto, Ouro Preto, Minas Gerais, Brazil. EEG signals were recorded from 51 volunteers using a Unicorn Hybrid Black wearable eight-channel EEG headset with dry electrodes and a sampling rate of 250 Hz. Each participant completed two recording sessions separated by at least 15 days. In each session, participants performed eight conditions: resting state with eyes open, resting state with eyes closed, real left-hand movements, real right-hand movements, simultaneous real movements of both hands, and the corresponding motor-imagery tasks. The released data are anonymized CSV files containing the raw EEG signals recorded during the central 60 seconds of each task. Files are organized in subject-specific folders using the pattern SXXX/SXXXTYYRZZ.csv, where XXX is the anonymized participant identifier, YY identifies the task, and ZZ identifies the run/session. The dataset is accompanied by scripts for reading the CSV files and is intended for research on EEG-based biometrics, wearable low-density EEG acquisition, motor-task EEG analysis, inter-session variability, and reproducible data-loading pipelines. 
\end{abstract}


\section{Introduction}
    Electroencephalography (EEG) has emerged as a promising biometric modality because brain activity contains subject-specific patterns that may support user identification and authentication \cite{fraschini2014eeg,freitas2022rede}. Compared with conventional biometric traits, EEG also captures physiological information associated with brain activity, creating opportunities for identity recognition based on signals that are difficult to reproduce or acquire without the user's participation.

    Despite this potential, practical EEG-based biometric systems remain challenging because conventional acquisition often requires specialized equipment, multiple electrodes, conductive gel, and controlled experimental conditions \cite{craik2019deep}. Wearable brain-computer interface devices provide a simpler alternative by reducing the number of electrodes and simplifying signal acquisition \cite{gtec2025}. However, the feasibility of biometric recognition using low-density dry-electrode EEG, particularly across temporally separated recording sessions, remains an important research problem.
    
\begin{figure}[!htb]
        \centering
        \includegraphics[width=0.35\linewidth]{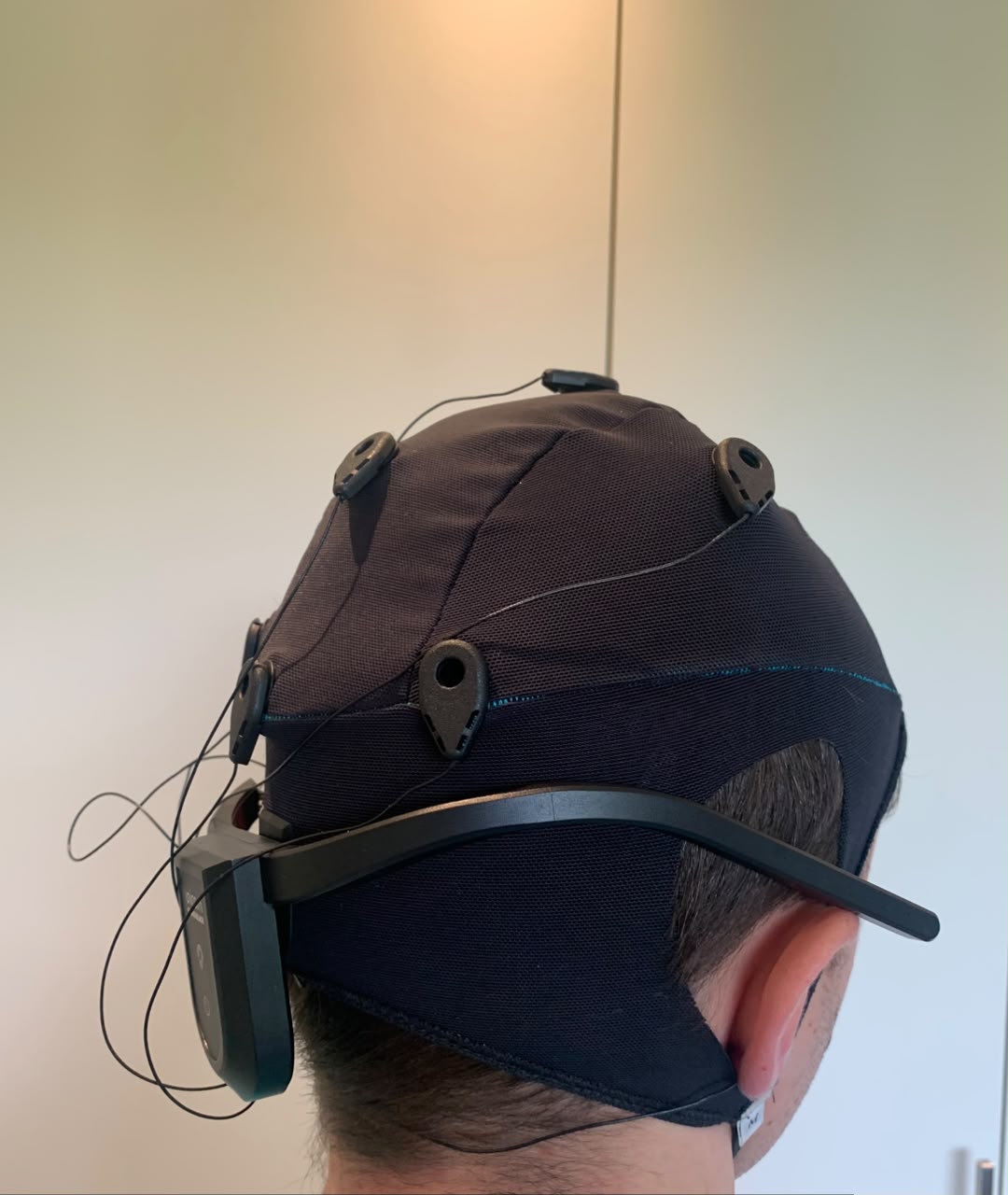}
        \caption{BCI Unicorn Hybrid Black.}
        \label{fig:bci}
    \end{figure}

    This work presents UFOP-EEG, a two-session EEG dataset acquired using the Unicorn Hybrid Black (Figure~\ref{fig:bci}) wearable headset \cite{gtec2025}. The dataset contains raw recordings from 51 participants collected through eight dry EEG channels at 250~Hz. Each participant completed resting-state, motor-execution, and motor-imagery tasks in two sessions separated by at least 15 days. This design supports research on EEG-based identification, verification, inter-session variability, motor-task analysis, channel selection, and the evaluation of machine-learning and deep-learning methods under a consistent low-density acquisition protocol.

    Unlike datasets restricted to a single acquisition session, UFOP-EEG enables the investigation of subject-specific EEG characteristics across temporally separated recordings. The dataset is released as raw CSV files together with scripts for data loading and structural validation, allowing researchers to define their own preprocessing and analysis pipelines.

    \subsection{Value of the Data}
        \begin{itemize}
            \item The data provide raw EEG recordings acquired with a low-density wearable headset using dry electrodes, supporting reuse in biometric and motor-task EEG research.
            \item The repeated-session design enables analyses of inter-session variability in EEG recordings collected at least 15 days apart.
            \item The task set includes resting-state, real motor-execution, and motor-imagery conditions, allowing researchers to build protocols for identification, verification, motor-task classification, or cross-task evaluation.
            \item The CSV organization and accompanying reading scripts support reproducible access to the raw signals without requiring proprietary preprocessing outputs.
            \item The data can be reused for channel-selection studies, artifact inspection, feature extraction, machine-learning pipelines, and comparisons between low-density wearable EEG and higher-density EEG datasets.
        \end{itemize}

    \subsection{Objective} 
        The objective of the data collection was to create a raw, anonymized, two-session EEG dataset acquired with a wearable dry-electrode headset for biometric and motor-task analyses. The dataset was organized to support reuse by researchers developing EEG-based authentication, verification, identification, and motor-task analysis methods.

\section{Data Description}
    UFOP-EEG contains raw EEG recordings organized by anonymized participant identifiers. The repository uses one directory per participant, and each recording follows the naming convention \texttt{SXXX/SXXXTYYRZZ.csv}, where \texttt{XXX} identifies the participant, \texttt{YY} identifies the experimental task, and \texttt{ZZ} identifies the recording session.

    The identifiers \texttt{S001}--\texttt{S051} correspond to the 51 participants included in the released dataset. Task identifiers range from \texttt{T01} to \texttt{T08}, whereas \texttt{R01} and \texttt{R02} represent the first and second recording sessions, respectively.

    Each participant performed the same eight experimental conditions in both sessions. Tasks \texttt{T01} and \texttt{T02} correspond to resting state with eyes open and eyes closed, respectively. Tasks \texttt{T03}, \texttt{T04}, and \texttt{T05} correspond to motor execution using the left hand, right hand, and both hands. Tasks \texttt{T06}, \texttt{T07}, and \texttt{T08} reproduce these conditions using motor imagery rather than physical execution. All these descriptions are summarized in Table~\ref{tab:tasks}.

    \begin{table}[!htb]
            \centering
            \resizebox{\linewidth}{!}{
                \begin{tabular}{|l|l|p{115mm}|}
                    \hline
                    \textbf{TC}
                        & \textbf{Condition}
                        & \textbf{Description}\\
                    \hline
                    T01
                        & Resting state, eyes open
                        & Participant remained seated at rest with eyes open.\\
                    T02
                        & Resting state, eyes closed
                        & Participant remained seated at rest with eyes closed.\\
                    T03
                        & Real left-hand movement
                        & Participant performed left-hand opening and closing movements.\\
                    T04
                        & Real right-hand movement
                        & Participant performed right-hand opening and closing movements.\\
                    T05
                        & Real movements of both hands
                        & Participant performed simultaneous opening and closing movements of both hands.\\
                    T06
                        & Motor imagery of left-hand movement
                        & Participant imagined the left-hand movement without executing it.\\
                    T07
                        & Motor imagery of right-hand movement
                        & Participant imagined the right-hand movement without executing it.\\
                    T08
                        & Motor imagery of both-hands movement
                        & Participant imagined the simultaneous both-hands movement without executing it.\\
                    \hline
                \end{tabular}            
            }
            \caption{Experimental conditions represented in UFOP-EEG. TC = Task code.}
            \label{tab:tasks}
        \end{table}

    Each released recording contains 60~s of signal, corresponding to 15,000 temporal samples per channel when no samples are missing. The CSV files contain eight EEG channels, do not include a header, and store channels as rows and temporal samples as columns. Each CSV file has eight rows and 15,000 columns.
    
    As presented in Table~\ref{tab:data}, the repository contains the raw EEG recordings, a \texttt{README.md} file describing the dataset organization, and Python scripts for reading and validating the data. The \texttt{read\_data.py} script loads the EEG files and extracts participant, task, and session identifiers from the file names. The \texttt{check\_data.py} script verifies file-name consistency, recording duration, numeric values, missing values, channel organization, and the expected number of samples.

    \begin{table}[!htb]
        \centering
        \begin{tabular}{|l|p{110mm}|}
            \hline
            \textbf{Repository component}
                & \textbf{Description} \\
            \hline
            README.md 
                & Description of the repository and the data/metadata available. \\
            LICENSE or data-use agreement
                & License used in the repository. \\
            read\_data.py
                & Script to read the data in the dataset.\\
            check\_data.py
                & Script to verify file-name consistency, the expected 60 s duration, numeric columns, missing values, channel order, and the number of samples per file.\\
            data/ 
                & Directory with the collected data.\\
            data/SXXX/ 
                & Directory of an anonymized subject with the data of each task.\\
            data/SXXX/SXXXTYYRZZ.csv 
                & Raw EEG CSV files organized by anonymized subject directory.\\
            \hline
        \end{tabular}
        \caption{Components of the repository.}
        \label{tab:data}
    \end{table}        
    
    \subsection{File-name convention}
        The File-name convention adopted in the UFOP-EEG dataset is presented in Table~\ref{tab:file-convention}.
        
        \begin{table}[!htb]
            \centering
            \begin{tabular}{|l|l|l|}
                \hline
                \textbf{Element}
                    & \textbf{Meaning}
                    & \textbf{Example}\\
                \hline
                SXXX
                    & Anonymized subject identifier.
                    & S001, S002, ..., S051\\
                TYY
                    & Task identifier.
                    & T01, T02, ..., T08\\
                RZZ
                    & Run/session identifier.
                    & R01 and R02 \\
                .csv
                    & Raw EEG signal file.
                    & Comma-separated values\\
                \hline
            \end{tabular}
            \caption{Convention used to name of UFOP-EEG files.}
            \label{tab:file-convention}
        \end{table}

\section{Experimental Design and Data Acquisition}
    
    The released dataset contains complete two-session recordings from 51 participants. Five additional volunteers completed only the first recording session and were therefore excluded from the final two-session dataset. Participants were required to be between 18 and 70 years old, understand and provide written informed consent, and be able to complete the proposed experimental procedures. Participants with significant communication or comprehension difficulties, or physical or motor limitations that prevented appropriate use of the acquisition device, were excluded.
    
    Participant ages ranged from 18 to 45 years, with a mean age of 24.46 $\pm$ 5.60 years. Of the 51 participants, 80.40\% were men and 19.60\% were women.

    EEG recordings were collected at the Institute of Exact and Biological Sciences (\textit{Instituto de Ciências Exatas e Biológicas}, ICEB), Universidade Federal de Ouro Preto, Ouro Preto, Minas Gerais, Brazil. Participants remained seated in front of a computer in a quiet environment with limited visual and auditory distractions. Before each acquisition session, participants remained at rest for several minutes before recording began.

    EEG data were acquired using an 8-channel wireless interface operating at a sampling rate of 250 Hz with 24-bit resolution and an input impedance above 1 G$\Omega$ \cite{gtec2025}. The equipment used was the Unicorn Hybrid Black wearable EEG headset from g.tec medical engineering GmbH, without conductive gel (dry electrodes).
    
\begin{figure}[!htb]
        \centering
        \includegraphics[width=0.5\linewidth]{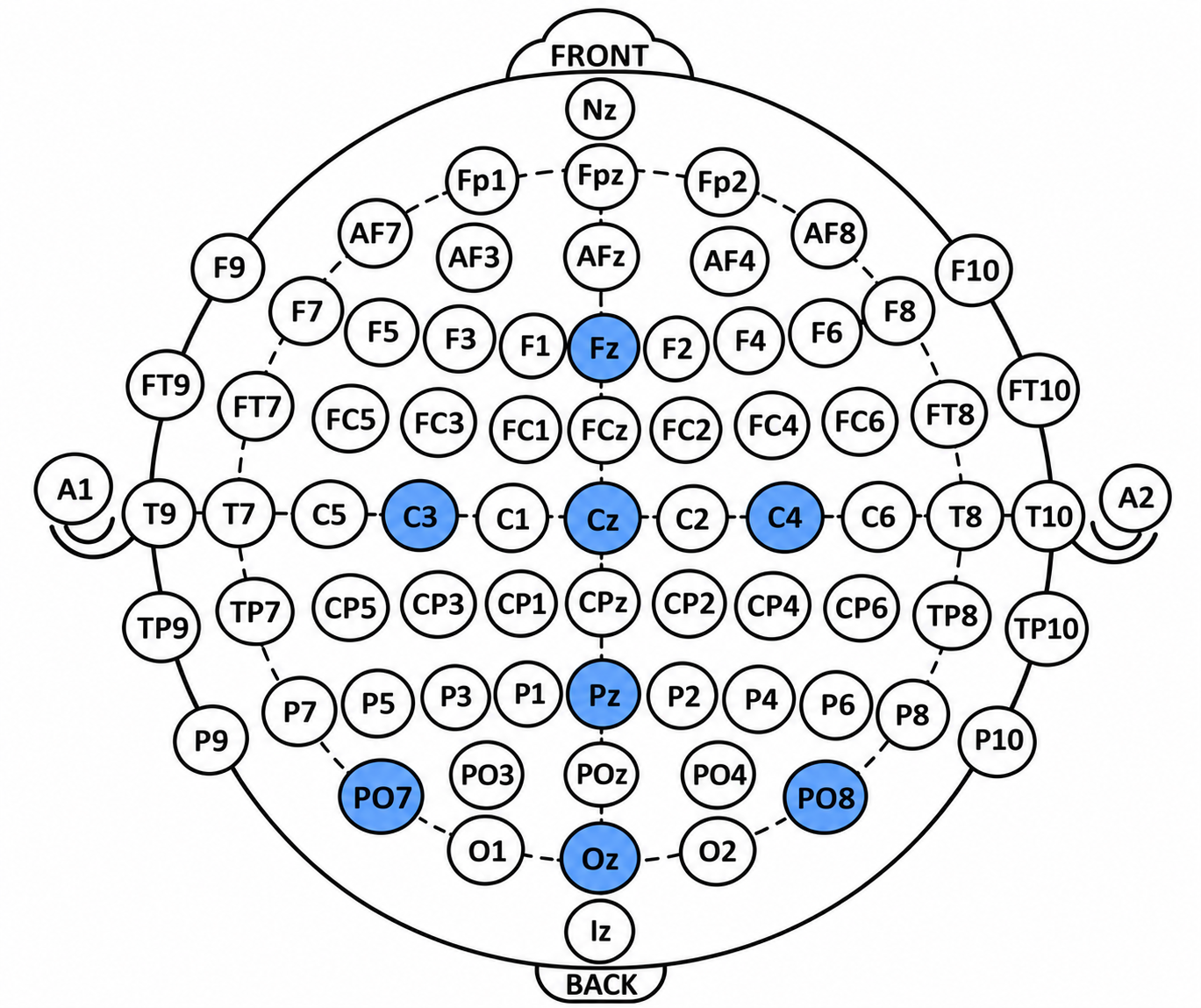}
        \caption{Positions of the eight EEG electrodes used by the Unicorn Hybrid Black headset according to the international 10--20 system. Adapted from \cite{hasan2025real}.}
        \label{fig:head}
    \end{figure}

    Data were transmitted via Bluetooth, and the device supported several hours of continuous battery-powered acquisition. The system also incorporated a three-axis accelerometer, while newer hardware revisions additionally provided gyroscope measurements. Although their information was not used and the electrode positions followed the international 10--20 system, as illustrated in Figure~\ref{fig:head}.
    
    Specific, the channel order is: 
    \begin{itemize}
        \item CH1: Fz -- frontal midline.
        \item CH2: C3 -- left central.
        \item CH3: Cz -- central midline.
        \item CH4: C4 -- right central.
        \item CH5: Pz -- parietal midline.
        \item CH6: PO7 -- left parieto-occipital.
        \item CH7: Oz -- occipital midline.
        \item CH8: PO8 -- right parieto-occipital.
    \end{itemize}

    This electrode configuration differs substantially from headsets designed primarily for frontal EEG acquisition, providing broader spatial coverage across the central, parietal, and occipital regions. In addition to the eight scalp electrodes, two adhesive electrodes are placed over the mastoid processes behind the ears. Besides, it is important to highlight that the signal recorded at each electrode does not represent an absolute voltage, but rather the potential difference relative to the reference electrode. For example, the Fz channel is defined as:
    \begin{equation}
        V_{Fz}=V(Fz)-V(\mathrm{REF}).        
    \end{equation}
    The same referencing principle applies to all EEG channels.
    
    The Unicorn Hybrid Black provides an input sensitivity of approximately $\pm 750$ mV, corresponding to a nominal differential input range from $-750$ mV to $+750$ mV before reaching the amplifier limits \cite{gtec2025}. This range is substantially larger than the amplitude typically observed in scalp EEG recordings, which is generally on the order of tens of microvolts.

    For practical visualization, EEG signals are commonly displayed within a much narrower amplitude range. The g.tec g.Pype documentation, for instance, adopts a display limit of $\pm 50~\mu$V, considering this range representative of typical EEG amplitudes. Thus, while the acquisition hardware supports input variations in the millivolt range, the physiological EEG activity of interest occupies only a small fraction of the available dynamic range.
    
    Each participant completed two acquisition sessions separated by at least 15 days. The same eight experimental conditions were recorded in both sessions. Each task lasted approximately 80~s during acquisition. The first and final 10~s were removed, resulting in 60~s of released EEG data per task.
    
    For tasks \texttt{T03}--\texttt{T08}, participants followed a video-guided protocol. Each cycle consisted of 2~s of motor execution or motor imagery followed by 3~s of rest. The same temporal structure was used throughout each task. This protocol provides recordings under different motor-related conditions and enables subsequent analyses of how subject-specific information varies across resting states, motor execution, and motor imagery.
    
    Each complete recording session lasted approximately 15~min. The released data consist exclusively of raw EEG signals; no filtered, segmented, normalized, feature-extracted, or model-derived representations are included.

\section{Data Validation and Reproducibility}

    The dataset is distributed with scripts for loading and validating the released recordings. Structural validation should ensure consistency with the file-naming convention, the presence of eight EEG channels, the expected 60-s recording duration, numeric signal values, the absence or explicit identification of missing values, the expected channel order, and the expected number of temporal samples.
    
    
    The repository is available at:
    \url{https://github.com/EdersonJr/Database-UFOP-EEG}.
    
    

    \subsection{Limitations}
    
        UFOP-EEG was collected at a single institution using a single commercial eight-channel wearable EEG device. Consequently, the dataset does not capture the variability associated with different acquisition systems, electrode configurations, or acquisition sites.
        
        The dataset contains two recording sessions separated by at least 15 days and therefore supports short- to medium-term inter-session analysis, but it does not characterize longer-term temporal stability across multiple months or years. In addition, only raw EEG signals are provided. Although this enables researchers to define their own preprocessing pipelines, comparisons across studies may depend on differences in artifact removal, filtering, segmentation, and feature extraction.

\section*{Ethics Statement}

    The study protocol was approved by the Research Ethics Committee of Universidade Federal de Ouro Preto under Certificate of Presentation for Ethical Consideration (\textit{Certificado de Apresentação para Apreciação Ética}, CAAE) No.~89618725.5.0000.5150 in October 2025. All participants provided written informed consent before data collection.
    
    The released EEG recordings were anonymized using participant identifiers following the \texttt{SXXX} convention. The consent procedure authorized controlled sharing of anonymized recordings for scientific research.

\section*{Declaration of Competing Interest}
    The authors declare that they have no known competing financial interests or personal relationships that could have influenced the work reported in this paper.

\section*{Declaration of Generative AI and AI-assisted Technologies in the Writing Process}
    During preparation of this manuscript, the authors used generative artificial intelligence tools for grammatical revision, text organization, and draft preparation. The authors reviewed and edited the manuscript and take full responsibility for its final content.

\section*{Data Availability}
    UFOP-EEG is a two-session, eight-channel, dry-electrode EEG dataset designed for biometric and motor-task analysis. The repository contains anonymized raw EEG recordings organized by participant, along with scripts for data loading and structural validation, as well as documentation describing participant, task, session, and channel organization.





\bibliographystyle{main}  
\bibliography{main}  

\end{document}